\documentclass[final,5p,times,twocolumn,authoryear]{elsarticle}

\usepackage[T1]{fontenc}
\usepackage[utf8]{inputenc}
\usepackage{amsmath}
\usepackage{amssymb}
\usepackage{graphicx}
\usepackage{xcolor}
\usepackage{booktabs}
\usepackage{caption}
\usepackage{subcaption}
\usepackage[hidelinks]{hyperref}

\newcommand{\fb}{F_{\rm b}}
\newcommand{\nusyn}{\nu_{\rm syn}}
\journal{Journal of High Energy Astrophysics}

\begin{document}

\begin{frontmatter}

\title{Do the Hardest Fermi-LAT Photons from BL Lac Objects Follow Their GeV Flares?}

\author[label1]{Sikandar Akbar\corref{cor1}}
\ead{darprince46@gmail.com}

\author[label2]{Zahir Shah}
\ead{zahir.shah@manipal.edu}

\author[label1]{Naseer Iqbal}
\author[label3]{Zeeshan Nazir}

\cortext[cor1]{Corresponding author}

\address[label1]{Department of Physics, University of Kashmir, Srinagar 190006, India}
\address[label2]{Manipal Centre for Natural Sciences, Manipal Academy of Higher Education, Manipal, Karnataka 576104, India}
\address[label3]{Department of Physics, Islamic University of Science and Technology, Kashmir 192122, India}

\begin{abstract}
High-synchrotron-peaked (HSP) BL Lac objects emit many of their photons above 100\,GeV while their GeV flux is low. Whether this needs a separate emission component in quiescence depends on how many such photons would arrive in quiescence if their rate only followed the GeV flux. We calculate this number for 111 BL Lac objects from the fourth catalog of hard Fermi Large Area Telescope (LAT) sources (4FHL), using 18392 LAT photons above 20\,GeV and flares defined from the 0.1$-$100\,GeV light curves. For 21 sources studied by Agarwal \& Paliya, 91\% of the photons above 100\,GeV arrive in quiescence and 92\% are expected there, so a separate component is not required. In the 65 HSPs, 1140 photons above 20\,GeV arrive in flares and 1047 are predicted. Simulations show that errors in the light curves cause part of this excess. The corrected ratio of observed to predicted photons is 1.06 (95\% interval 0.99$-$1.14), which is not a significant excess. For flares defined relative to the surrounding year it is 1.21 (1.07$-$1.37). For 44 intermediate- and low-synchrotron-peaked (ISP and LSP) sources the corrected ratio is 1.18 (1.03$-$1.27), but only after a rule added later removes failed light-curve bins; without the rule it is 1.09 (0.82$-$1.25). BL\,Lac itself carries much of this excess. The median fraction of time spent in flares falls from 22\% in flat spectrum radio quasars to 6.7\% in ISP and LSP sources and 1.4\% in HSPs.
\end{abstract}


\end{frontmatter}

\section{Introduction}\label{sec:intro}

Blazars are active galactic nuclei whose relativistic jets point close to our line of sight \citep{1995PASP..107..803U,2019ARA&A..57..467B}. BL Lac objects are the blazars with weak or absent optical emission lines. They are sorted by the frequency $\nusyn$ of their synchrotron peak into low-, intermediate- and high-synchrotron-peaked sources (LSP, ISP and HSP; \citealt{2010ApJ...716...30A}). In HSPs the synchrotron peak lies at ultraviolet or X-ray frequencies and the inverse Compton peak near or above 100\,GeV, so HSPs dominate the extragalactic sky at very high energies \citep[VHE, $E>100$\,GeV;][]{Biteau2020NatAs}. Without bright external photon fields, the high-energy emission of HSPs is usually modelled as synchrotron self-Compton radiation. The most extreme of them have synchrotron peaks in the hard X-ray band \citep{Ghisellini1999APh,2001A&A...371..512C}.

The Fermi Large Area Telescope (LAT) observes the whole sky every three hours, so it records photons in every state of a source. In this paper, \textit{hard photons} are photons with an energy above 20\,GeV, and the \textit{GeV flux} is the photon flux between 0.1 and 100\,GeV. \citet{2026ApJS..282...35A} used the LAT to find 144 VHE-emitting HSPs among 1045 3HSP sources \citep{Chang2019A&A} and, for the sources with enough VHE photons and variable light curves, found that a considerable fraction of the VHE photons arrive in quiescent periods. \citet{Naseef2026} reached a similar conclusion for Compton-dominated blazars, with about half of the VHE photons in flares and half in quiescence. A fraction of this kind needs a reference value. HSPs spend most of their time in quiescence, so many hard photons arrive in quiescence simply because this state lasts longer. During a flare the GeV flux is higher, and if the spectrum keeps its shape, the rate of hard photons rises by the same factor. The expected fraction in flares therefore depends on how long the flares last and how bright they are.

In a companion paper \citep{Akbar:2026dct} we tested this directly for flat spectrum radio quasars (FSRQs). We counted the hard photons in flares defined in advance and compared the count with the number expected if the hard-photon rate followed the GeV flux. Flares in 27 FSRQs contained 11\% more hard photons than expected, or 8\% after correction for a small bias of the method, and the corrected interval still allows no excess. The excess came mainly from the strongest flares. Eight Compton-dominated comparison blazars showed no significant effect. The comparison group was too small to tell whether the excess depends on the bright broad-line region of FSRQs.

Here we apply the same test to 111 BL Lac objects from 4FHL. The sample is four times larger than the FSRQ sample and covers the full range of synchrotron peak frequencies. We ask three questions. Do HSPs have more VHE photons in quiescence than expected if the hard-photon rate follows the GeV flux? Does the spectrum also harden in flares of sources without bright external photon fields? How does the time spent in flares depend on $\nusyn$? Section~\ref{sec:sample} describes the sample and Section~\ref{sec:data} the data. Section~\ref{sec:method} gives the method and the order of the tests, which was fixed in advance. Section~\ref{sec:results} presents the results, Section~\ref{sec:discussion} discusses them and Section~\ref{sec:summary} summarises.

\section{Sample}\label{sec:sample}

The 4FHL catalog \citep{Acero2026_4FHL} lists 673 sources detected between 50\,GeV and 2\,TeV in 16 years of LAT data, 75\% of them BL Lacs. It contains 504 BL Lacs (19 identified, \texttt{BLL}, and 485 associated, \texttt{bll}). We matched them with 4FGL-DR4 \citep{2020ApJS..247...33A,4fgl_dr4} by name and then by position, which gave a counterpart for 502.

The test needs a GeV light curve with flares. The Fermi-LAT Light Curve Repository \citep[LCR;][]{2023ApJS..265...31A} covers only 4FGL sources with a variability index above 21.67. Of the 502 sources, 323 pass this threshold, and the LCR provides light curves for 222 of them (72 with weekly and 150 with monthly cadence; Section~\ref{sec:lcr}). Steady BL Lacs therefore cannot enter the test, and the sample is biased toward variable sources.

The test also needs photons. For each source we estimated the number of photons above 20\,GeV from the 4FHL model counts above 50\,GeV, $\hat{N}_{20}=N_{50}\,2.5^{\Gamma-1}$, with the 4FHL photon index $\Gamma$ clipped to 1.5$-$4. We kept sources with $\hat{N}_{20}\ge100$, a threshold chosen from the number of sources it gives and fixed before any photons were downloaded. We also kept all 21 sources of the light-curve subset of \citet{2026ApJS..282...35A}, those with a 4FGL-DR4 variability index above 70 and at least 10 VHE photons, so that their result can be tested directly. All 21 have LCR light curves. The final sample has 111 sources.

We took the synchrotron peak frequency and the SED class from 4LAC-DR3 \citep{2022ApJS..263...24A}: LSP for $\nusyn<10^{14}$\,Hz, ISP for $10^{14}\le\nusyn<10^{15}$\,Hz and HSP above. The sample has 65 HSPs, 44 ISP or LSP sources, which we analyse together, and two sources without an SED class. Of the 144 VHE emitters of \citet{2026ApJS..282...35A}, 44 are in the sample. The sources are listed in Table~\ref{tab:sample} (\ref{app:sample}). Four sources (PKS\,0426$-$380, PKS\,0537$-$441, OJ\,014 and MG2\,J043337+2905) are also in the comparison group of \citet{Akbar:2026dct}.

\section{Data}\label{sec:data}

The data reduction is the same as in \citet{Akbar:2026dct}, and we summarise it here.

\subsection{GeV light curves}\label{sec:lcr}

We used the 0.1$-$100\,GeV photon-flux light curves of the LCR with the photon index fixed to the 4FGL value. For bins with a test statistic $\mathrm{TS}<4$ the LCR gives a 95\% upper limit instead of a flux. The LCR also provides fluxes with the index free in each bin. These have larger errors and contain failed fits, so we use them only for a check (Section~\ref{sec:checks}) and to measure the photon index (Section~\ref{sec:index}). We used weekly bins when at least half of the weekly bins are detections and monthly bins otherwise; 58 sources have weekly and 53 monthly cadence. Bins whose LCR fit did not converge are excluded; the remaining bins are the good time bins.

\subsection{Hard photons and source probabilities}\label{sec:photons}

We extracted Pass~8 \citep{Atwood_2009,bruel2018} \texttt{SOURCE} class events between 20\,GeV and 2\,TeV within $3^\circ$ of each source, from 2008 August 4 to 2026 October 27, from the Space Science Data Center of the Italian Space Agency. We applied a zenith-angle cut of $105^\circ$ and the standard quality filter, with the good time intervals of \citet{Akbar:2026dct}. For each source we fitted an unbinned likelihood model \citep{1996ApJ...461..396M} with the Fermitools \citep{Fermitools2019}, containing all 4FGL-DR4 sources within $5^\circ$ as power laws between 20\,GeV and 2\,TeV and the standard diffuse templates \citep{2016ApJS..223...26A}. All 111 fits converged, with target TS between 101 and 34420. We then used \texttt{gtsrcprob} with the fitted model to calculate, for every event, the probability $P_{\rm src}$ that it comes from the target, and kept photons with $P_{\rm src}\ge0.9$. The same threshold is used in the LAT catalog of gamma-ray bursts \citep{Ajello2019_GRB}, and Section~\ref{sec:checks} tests other values. This gives 18392 photons in good time bins, 13341 from HSPs and 4965 from ISP and LSP sources. Mkn\,421 alone contributes 2255. The upper limit of 2\,TeV is that of the selection. Eighty photons lie above 500\,GeV, 36 of them from Mkn\,421, which also has the most energetic one (1.7\,TeV); 1ES\,1959+650, Mkn\,501, 1RXS\,J054357.3$-$553206 and PKS\,2155$-$304 each have a photon above 1\,TeV.

\subsection{Exposure}\label{sec:expo}

For each light-curve bin we computed the exposure above 20\,GeV, the effective area multiplied by the observing time, at the source position with \texttt{gtexposure}. The tests compare bins of the same source, so only the ratios of the exposures matter.

\section{Method}\label{sec:method}

The method is that of \citet{Akbar:2026dct}. We give here what is needed to follow the results.

\subsection{Activity states}\label{sec:states}

We segmented each light curve into Bayesian blocks \citep{Scargle2013}, using the detected bins and a false-positive rate $p_0=0.05$. The global baseline $\fb$ is the median flux of all bins, where a bin with only an upper limit enters with half of that limit. A block is a flare if its flux exceeds $K\fb$, with $K=2$, and also lies more than $3\sigma$ above $\fb$. All bins in a flare block are flare bins and all other bins are quiet. Bins with only an upper limit are always quiet. With the global baseline a source that stays bright for years counts as flaring throughout. We therefore also used a local baseline, the median flux within a 365-day window around each bin, which selects flares relative to the surrounding year.

\subsection{Null hypotheses and the ratio $R$}\label{sec:nulls}

Each source $s$ has $N_s$ hard photons, of which $n_s$ fall in flare bins. We compare this number with two predictions. Let bin $i$ have exposure $\epsilon_i$ and GeV flux $F_i$.

\textit{Null~A}: the hard-photon rate is constant, and the probability that a photon falls in a flare bin is $p_A=\sum_{\rm flare}\epsilon_i/\sum\epsilon_i$.

\textit{Null~B}: the hard-photon rate is proportional to the GeV flux, and the probability is $p_B=\sum_{\rm flare}\epsilon_iF_i/\sum\epsilon_iF_i$. Null~B describes a source whose spectrum keeps its shape while its brightness changes. More photons in flares than Null~B predicts means that the emission above 20\,GeV rises more than the GeV flux during flares. Null~B is the main test.

We add the observed and the expected numbers of flare photons over the sources and define the ratio
\begin{equation}
R=\frac{N_{\rm obs}}{N_{\rm exp}}=\frac{\sum_sn_s}{\sum_sN_s\,p_{B,s}}.
\end{equation}
$R=1$ if the hard photons follow the GeV flux, and $R>1$ if flares contain an excess of hard photons. Sources without flare bins add nothing to $N_{\rm obs}$ or $N_{\rm exp}$. All values of $R$ below refer to Null~B.

We use three measures of uncertainty. (i)~The source bootstrap: we draw the sources at random with replacement, recalculate $R$, and repeat this $2\times10^4$ times. The central 95\% of the values is the interval of $R$. It includes the differences between sources and is our main measure of uncertainty. (ii)~The binomial significance $z$ of the excess, which includes only the photon noise of this sample. The counts scatter more than a binomial distribution allows, so we divide $z$ by $\sqrt{\phi}$, where the overdispersion factor $\phi$ is measured from the scatter of the counts in the Bayesian blocks, and quote $z_\phi=z/\sqrt{\phi}$. (iii)~The sign test: the number of sources with an excess and with a deficit, and the one-sided probability of at least that many excesses if both are equally likely.

\subsection{Flare factor}\label{sec:kdef}

$R$ cannot be compared directly between groups of sources that spend different amounts of time in flares. If most photons are already expected in flares, as in FSRQs, $R$ cannot become much larger than 1 even if flares are much harder. We therefore also use the flare factor $k$ of \citet{Akbar:2026dct}: in flare bins, the number of hard photons per unit GeV flux and exposure is $k$ times that in quiet bins. The probability of a flare photon is then
\begin{equation}
q_s=\frac{k\,p_{B,s}}{k\,p_{B,s}+1-p_{B,s}},
\end{equation}
and the maximum-likelihood value of a common $k$ follows from $\sum_sn_s=\sum_sN_sq_s$. Null~B corresponds to $k=1$. The comparison of $k$ between groups was added after the results were known.

\subsection{Simulations and the measurement bias}\label{sec:e2e}

$R$ need not equal 1 even when the hard photons follow the GeV flux exactly. Flares are selected from measured fluxes, half an upper limit is not the true flux of an undetected bin, and Null~B uses the measured fluxes while the photons follow the true flux. We measured this bias with the end-to-end simulation of \citet{Akbar:2026dct}. For each source we built a true light curve from its Bayesian blocks with lognormal scatter. We then drew measured fluxes, errors, TS values and upper limits from the error model of the source, found the blocks and flares again with the same rules, and drew photons from the true flux without any hardening. A factor on the true flux of the upper-limit bins, limited to 0.01$-$2, was tuned so that the simulated fraction of upper limits matches the observed one. We ran 500 simulations for each configuration.

The ratio of the simulated mean counts, $R_{\rm sim}$, is the value expected without hardening. The corrected ratio is $R_{\rm corr}=R/R_{\rm sim}$. For its interval we resampled the sources together with their simulated counts, so $R_{\rm sim}$ changes with the sources drawn.

For a few sources the simulation does not reproduce the light curve. In two HSPs (1ES\,0806+524 and B3\,0133+388) and three ISP or LSP sources (4C\,+47.08, MH\,2136$-$428 and TXS\,1055+567) the simulated fraction of upper limits is 0.1$-$0.5 higher than the observed one. The simulation then creates flares that carry few photons, which lowers $R_{\rm sim}$ to 0.86$-$0.99 depending on the configuration. We treat these sources in two ways and give both results. We leave them out of $R$ and $R_{\rm sim}$, or we keep them in $R$ and assume that they have no bias. For all other sources the simulated fraction of upper limits agrees with the observed one to 0.02 and the simulated fraction of flare bins to 0.07 (the closest case is 1ES\,1959+650). The list of failed sources is the same for tolerances between 0.03 and 0.10 on the first and between 0.07 and 0.20 on the second.

\subsection{Pre-registered tests}\label{sec:prereg}

Before the photon arrival times were compared with the light curves, we wrote down the sample rule, the flare rules and the order of the tests. The main test is Null~B with the global baseline for the HSPs. The ISP and LSP sources are the second test. The local baseline is the third. The fourth is the light-curve subset of \citet{2026ApJS..282...35A}, called AP21 below, once with our cuts and once with theirs (photons above 100\,GeV with $P_{\rm src}\ge0.95$). The variations of the flare rules and of the probability cut ($p_0=0.01$ and 0.1, $K=1.5$ and 3, $2\sigma$ and $5\sigma$, $P_{\rm src}\ge0.8$ and 0.95), the free-index fluxes and the second event class were planned as checks.

\subsection{Changes after the first comparison}\label{sec:changes}

One rule was added after the first comparison. In GB6\,J1037+5711 a single weekly bin held 74\% of the Null~B weight of the source. Its flux was more than 100 times the median of the source and more than ten times that of any other bin. Bins like this are failed light-curve fits. We now mark such a bin as bad if its flux is more than 100 times the median detected flux of the source and more than 10 times the highest detection that does not meet this condition. We call this the \textit{spike rule}. It removes seven bins in five sources from the test (PKS\,0235+164, GB6\,J1037+5711, TXS\,0518+211, three bins of AP\,Librae, and PKS\,2005$-$489) and none in the FSRQ sample of \citet{Akbar:2026dct}. Because the rule was suggested by the results, we give the global-baseline results both without it (\textit{pre-registered}) and with it. In the pre-registered states four of these five sources (all but PKS\,0235+164) also fail in the end-to-end simulation.

Other steps added after the first comparison are the bias simulation and the treatment of the sources it cannot reproduce, the flare factor, the values $K=2.5$ and 4, the split into energy bands, the removal of each bin's own photons, the cleaning of the free-index fluxes, the photon-index comparison and the window search.

\section{Results}\label{sec:results}

\subsection{HSP BL Lacs}\label{sec:hsp}

Of the 65 HSPs, 40 have flare bins. With the global baseline, 1140 of the 13341 hard photons of the HSPs fall in flare bins (Table~\ref{tab:stack}). Null~A, which accounts only for exposure, predicts 421, so hard photons arrive preferentially when the GeV flux is high. Null~B predicts 1047.1. The ratio is $R=1.089$, with a 95\% interval of 1.02$-$1.18.

Part of this excess comes from the measurement of the light curves. The simulations without hardening give $R_{\rm sim}=1.029$, and the corrected ratio is $R_{\rm corr}=1.06$ with an interval of 0.99$-$1.14 (Table~\ref{tab:bias}). The pre-registered states give 1.06$-$1.07. The main test therefore shows no significant excess: HSP hard photons follow the GeV flux within the errors. The number of sources with an excess, 25 of 40, agrees with this, because the simulations without hardening give 23 on average.

\begin{figure*}
\centering
\includegraphics[width=\textwidth]{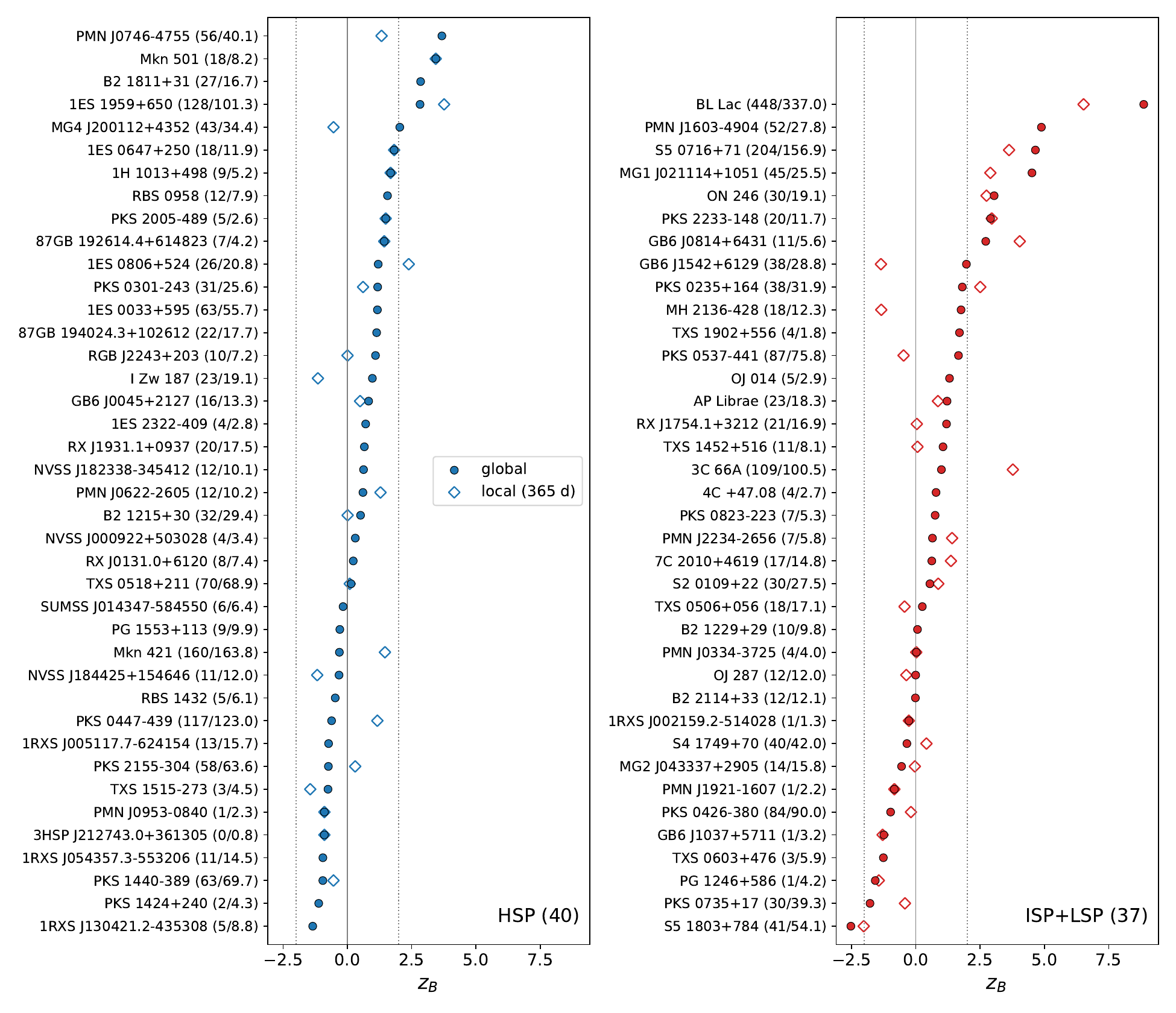}
\caption{Deviation of the observed number of flare photons ($E\ge20$\,GeV, $P_{\rm src}\ge0.9$) from the Null~B expectation, $z_B=(n_s-N_sp_{B,s})/\sqrt{N_sp_{B,s}(1-p_{B,s})}$, for the 40 HSPs (left) and 37 ISP and LSP sources (right) with flare bins, sorted by $z_B$. Filled circles: global baseline; open diamonds: 365-day local baseline (both with $K=2$ and the spike rule). Numbers in parentheses give observed/expected flare photons for the global baseline. Dotted lines mark $z_B=\pm2$. The values are not corrected for overdispersion.}
\label{fig:zb}
\end{figure*}

The excess before correction comes from a few sources (Figure~\ref{fig:zb}). Mkn\,501 (18 photons against 8.2 expected, from only two flare bins), 1ES\,1959+650 (128 against 101.3), PMN\,J0746$-$4755 (56 against 40.1), B2\,1811+31 (27 against 16.7) and MG4\,J200112+4352 (43 against 34.4) contribute 71 of the 93 excess photons. Without 1ES\,1959+650, $R_{\rm corr}$ falls to 1.03. The brightest HSPs show no excess: Mkn\,421 (160 against 163.8), PKS\,2155$-$304 (58 against 63.6) and PKS\,0447$-$439 (117 against 123.0).

As planned, we also separate the two cadences. The 27 weekly HSPs give $R=1.05$ (0.98$-$1.17) and the 38 monthly ones 1.18. Monthly light curves show a flare reliably only if it lasts about three months or longer (Section~\ref{sec:duty}), and the bias simulation is least reliable for them (Section~\ref{sec:limits}). In 11 monthly HSPs even 90-day flares are recovered with a probability below 0.8. Their quiet bins are not evidence for quiescent emission. None of these sources is in AP21.

With the local baseline, 370 photons fall in flare bins against 299.5 expected. Here the excess remains after the correction: $R_{\rm corr}=1.21$ (1.07$-$1.37). Flares that stand out from the surrounding year may therefore be harder in HSPs, although this was the third test in our order and the main test does not show it.

\begin{table*}[t]
\centering
\caption{Hard photons in flare bins compared with the Null~B expectation ($E\ge20$\,GeV, $P_{\rm src}\ge0.9$).}
\label{tab:stack}
\footnotesize
\begin{tabular}{llcccccccc}
\toprule
Group & Baseline & Version & $N$ & $N_{\rm obs}$ & $N_{\rm exp}$ & $R$ & 95\% interval & $z_\phi$ & Excess/deficit \\
\midrule
HSP & global & pre-registered & 13341 & 1140 & 1038.2 & 1.098 & 1.03$-$1.19 & +2.6 & 25/15 \\
HSP & global & spike rule & 13341 & 1140 & 1047.1 & 1.089 & 1.02$-$1.18 & +2.4 & 25/15 \\
HSP & local (365 d) & spike rule & 13341 & 370 & 299.5 & 1.235 & 1.11$-$1.40 & +3.2 & 17/7 \\
ISP+LSP & global & pre-registered & 4965 & 1502 & 1363.6 & 1.101 & 0.84$-$1.27 & +3.4 & 24/13 \\
ISP+LSP & global & spike rule & 4965 & 1501 & 1249.7 & 1.201 & 1.07$-$1.29 & +7.2 & 25/12 \\
ISP+LSP & local (365 d) & spike rule & 4965 & 620 & 477.8 & 1.298 & 1.07$-$1.42 & +5.8 & 16/13 \\
All & global & spike rule & 18392 & 2641 & 2296.8 & 1.150 & 1.07$-$1.23 & +6.7 & 50/27 \\
\bottomrule
\end{tabular}

\par\vspace{3pt}
\begin{minipage}{\textwidth}\footnotesize\textit{Notes.} Pre-registered: flare states as fixed before the comparison. Spike rule: failed light-curve bins removed (Section~\ref{sec:changes}). $N$: hard photons in good time bins after the spike rule, given for all versions. $N_{\rm obs}$, $N_{\rm exp}$: observed and expected number in flare bins. $R=N_{\rm obs}/N_{\rm exp}$, not corrected for the measurement bias (Table~\ref{tab:bias}). 95\% interval: source bootstrap of $R$. $z_\phi$: binomial significance divided by $\sqrt{\phi}$; it includes only the photon noise of this sample and overstates the significance for the population of sources, which the interval gives. Excess/deficit: number of sources with more/fewer flare photons than expected, among the sources with flare bins. All: includes the two sources without an SED class, which have no flare photons.\end{minipage}
\end{table*}

\begin{table*}[t]
\centering
\caption{Ratios corrected for the measurement bias, $R_{\rm corr}=R/R_{\rm sim}$, for two treatments of the sources that the simulation cannot reproduce (Section~\ref{sec:e2e}).}
\label{tab:bias}
\footnotesize
\begin{tabular}{lllccccccc}
\toprule
&  &  &  & \multicolumn{3}{c}{Failed sources left out} & \multicolumn{3}{c}{All sources} \\
\cmidrule(lr){5-7}\cmidrule(lr){8-10}
Group & Baseline & Version & $R_{\rm sim}$ & $R_{\rm corr}$ & 95\% & $\sigma$ & $R_{\rm corr}$ & 95\% & $\sigma$ \\
\midrule
HSP & global & spike rule & 1.029 & 1.055 & 0.99$-$1.14 & 1.6 & 1.059 & 0.99$-$1.14 & 1.7 \\
HSP & global & pre-registered & 1.030 & 1.056 & 0.99$-$1.15 & 1.5 & 1.068 & 1.00$-$1.15 & 1.9 \\
HSP & local (365 d) & spike rule & 1.009 & 1.213 & 1.07$-$1.37 & 2.7 & 1.224 & 1.09$-$1.38 & 2.8 \\
ISP+LSP & global & spike rule & 1.019 & 1.176 & 1.03$-$1.27 & 2.4 & 1.179 & 1.04$-$1.27 & 2.5 \\
ISP+LSP & global & pre-registered & 1.016 & 1.163 & 1.01$-$1.26 & 2.0 & 1.085 & 0.82$-$1.25 & 0.7 \\
ISP+LSP & local (365 d) & spike rule & 1.013 & 1.288 & 1.06$-$1.41 & 2.4 & 1.281 & 1.04$-$1.40 & 2.3 \\
AP21 & global & spike rule & 1.011 & 1.040 & 0.96$-$1.15 & 0.9 & 1.045 & 0.97$-$1.16 & 1.0 \\
\bottomrule
\end{tabular}

\par\vspace{3pt}
\begin{minipage}{\textwidth}\footnotesize\textit{Notes.} Hard photons with $P_{\rm src}\ge0.9$. $R_{\rm sim}$: ratio in 500 simulations without hardening, failed sources left out. 95\% and $\sigma$: from a bootstrap that resamples the sources together with their simulated counts ($2\times10^4$ resamplings); $\sigma$ is the one-sided Gaussian equivalent of the fraction of resampled $R_{\rm corr}$ at or below 1. All sources: the failed sources are kept in $R$ and assumed to have no bias. Failed sources: 1ES\,0806+524 and B3\,0133+388 (HSP); 4C\,+47.08, MH\,2136$-$428 and TXS\,1055+567 (ISP+LSP); in the pre-registered states also PKS\,2005$-$489 and TXS\,0518+211 (HSP), AP\,Librae and GB6\,J1037+5711 (ISP+LSP); 1ES\,0806+524 (AP21).\end{minipage}
\end{table*}

\subsection{ISP and LSP BL Lacs}\label{sec:isp}

The 44 ISP and LSP sources spend more time in flares and have fewer photons than the HSPs. Their result depends on the spike rule. In the pre-registered states $R=1.101$, and the interval of 0.84$-$1.27 includes 1. The reason is the failed bin in GB6\,J1037+5711 (Section~\ref{sec:changes}), which alone adds 114 photons to the expectation of the group. With the spike rule, 1501 photons are observed against 1249.7 expected, $R=1.201$ (1.07$-$1.29).

After the bias correction the spike-rule value is $R_{\rm corr}=1.18$ (1.03$-$1.27), and it is the same for both treatments of the sources that the simulation cannot reproduce. In the pre-registered states the two treatments differ: 1.16 (1.01$-$1.26) if the failed sources, among them GB6\,J1037+5711, are left out, and 1.09 (0.82$-$1.25) if all sources are kept. BL\,Lac itself carries much of the excess. Without it, $R_{\rm corr}$ with the spike rule falls to 1.12. With the local baseline $R_{\rm corr}=1.29$ (1.06$-$1.41).

None of the corrected ratios in Table~\ref{tab:bias} deviates from 1 by $3\sigma$, and the tests of a group share most of their photons, so they are not independent. Sections~\ref{sec:ap}$-$\ref{sec:scan} use the spike rule.

\subsection{Comparison with FSRQs}\label{sec:kcomp}

The corrected ratio of the HSPs, 1.06, looks similar to the 1.08 of the FSRQs \citep{Akbar:2026dct}. The two numbers do not mean the same change of the spectrum. Null~B already puts 64\% of the hard photons of the FSRQs in flares, but only 10\% of those of the HSPs (sources with flare bins), and the same hardening gives a smaller $R$ in the FSRQs.

The flare factor removes this difference (Table~\ref{tab:kfac}). The FSRQs have $k=1.49$, or 1.36 after a bias correction from simulations \citep{Akbar:2026dct}. For the HSPs $k=1.11$ (1.03$-$1.24). An approximate correction, which divides the observed count by $R_{\rm sim}$ before $k$ is calculated, gives 1.07 (0.99$-$1.19). If flares of HSPs had the flare factor of FSRQs, 1.36, the HSPs would show $R\approx1.28$. This lies above the 95\% interval of their $R$ (1.02$-$1.18), so the data disfavour $k=1.36$ for the HSPs. The error of $k$ for the FSRQs is large, however. In the source bootstrap the corrected $k$ of the FSRQs is at or below that of the HSPs in 11\% of cases, so a difference between the two classes is suggested but not established. The ISP and LSP sources, with the spike rule, have $k=1.37$ (1.11$-$1.61), close to the FSRQs.

\begin{table*}[t]
\centering
\caption{Flare factor $k$: hard photons per unit GeV flux in flare bins relative to quiet bins (global baseline, $K=2$, spike rule).}
\label{tab:kfac}
\footnotesize
\begin{tabular}{lcccc}
\toprule
Group & $N_{\rm exp}/N$ & $k$ & $k_{\rm corr}$ & $\Delta\Gamma$ \\
\midrule
HSP & 0.10 & 1.11 (1.03$-$1.24) & 1.07 (0.99$-$1.19) & 0.01 \\
ISP+LSP & 0.27 & 1.37 (1.11$-$1.61) & 1.32 (1.08$-$1.55) & 0.05 \\
\quad without BL\,Lac & 0.23 & 1.25 (1.07$-$1.43) & 1.21 (1.04$-$1.38) & 0.04 \\
FSRQ & 0.64 & 1.49 (1.03$-$2.15) & 1.32 (0.93$-$1.81) & 0.05 \\
\bottomrule
\end{tabular}

\par\vspace{3pt}
\begin{minipage}{\textwidth}\footnotesize\textit{Notes.} Added after the results were known. Sources with flare bins only. $N_{\rm exp}/N$: fraction of the hard photons that Null~B puts in flares. $k_{\rm corr}$: $k$ calculated after dividing $N_{\rm obs}$ by $R_{\rm sim}$ of Table~\ref{tab:bias}, or by 1.03 for FSRQs; simulations of $k$ itself give 1.36 for FSRQs \citep{Akbar:2026dct}. Parentheses: 95\% source bootstrap. $\Delta\Gamma=\ln k_{\rm corr}/\ln200$: decrease of the photon index in flares that would give $k_{\rm corr}$ (Section~\ref{sec:hard}). FSRQ counts from \citet{Akbar:2026dct}. For the ISP and LSP sources $k$ depends on the spike rule, as $R$ does.\end{minipage}
\end{table*}

\subsection{\texorpdfstring{Photons above 100\,GeV and the sources of \citet{2026ApJS..282...35A}}{Photons above 100 GeV and the sources of Agarwal and Paliya}}\label{sec:ap}

This is the direct test of the VHE photons in quiescence. AP21 contains 21 sources, 17 of them with flare bins. We used the selection of \citet{2026ApJS..282...35A}: photons above 100\,GeV with $P_{\rm src}\ge0.95$. Of 1342 such photons, 119 (8.9\%) arrive in flare bins. Null~B expects 104.7 (7.8\%) and Null~A 41.8 (3.1\%). So 91\% of the VHE photons of these sources arrive in quiescence, and 92\% are expected there if the hard-photon rate follows the GeV flux. The ratio is $R=1.14$ (0.996$-$1.30), and 1.07 in the pre-registered states. With our own selection ($E\ge20$\,GeV, $P_{\rm src}\ge0.9$) it is 1.06 (0.98$-$1.17), or 1.04 (0.96$-$1.15) after the bias correction, and 0.94 in the pre-registered states. The bias above 100\,GeV was not simulated for this subset.

The result does not depend on the three monthly light curves in AP21. The 18 weekly sources, a planned check, give 1.05 (0.97$-$1.18) with our selection and 1.10 (0.95$-$1.27) with that of \citet{2026ApJS..282...35A} (pre-registered 0.93 and 1.03). For all HSPs, 140 of the 1632 photons above 100\,GeV with $P_{\rm src}\ge0.9$ fall in flare bins (8.6\%), against 128.4 expected ($R=1.09$).

\subsection{Dependence on flare amplitude}\label{sec:ktrend}

\begin{figure}
\centering
\includegraphics[width=\columnwidth]{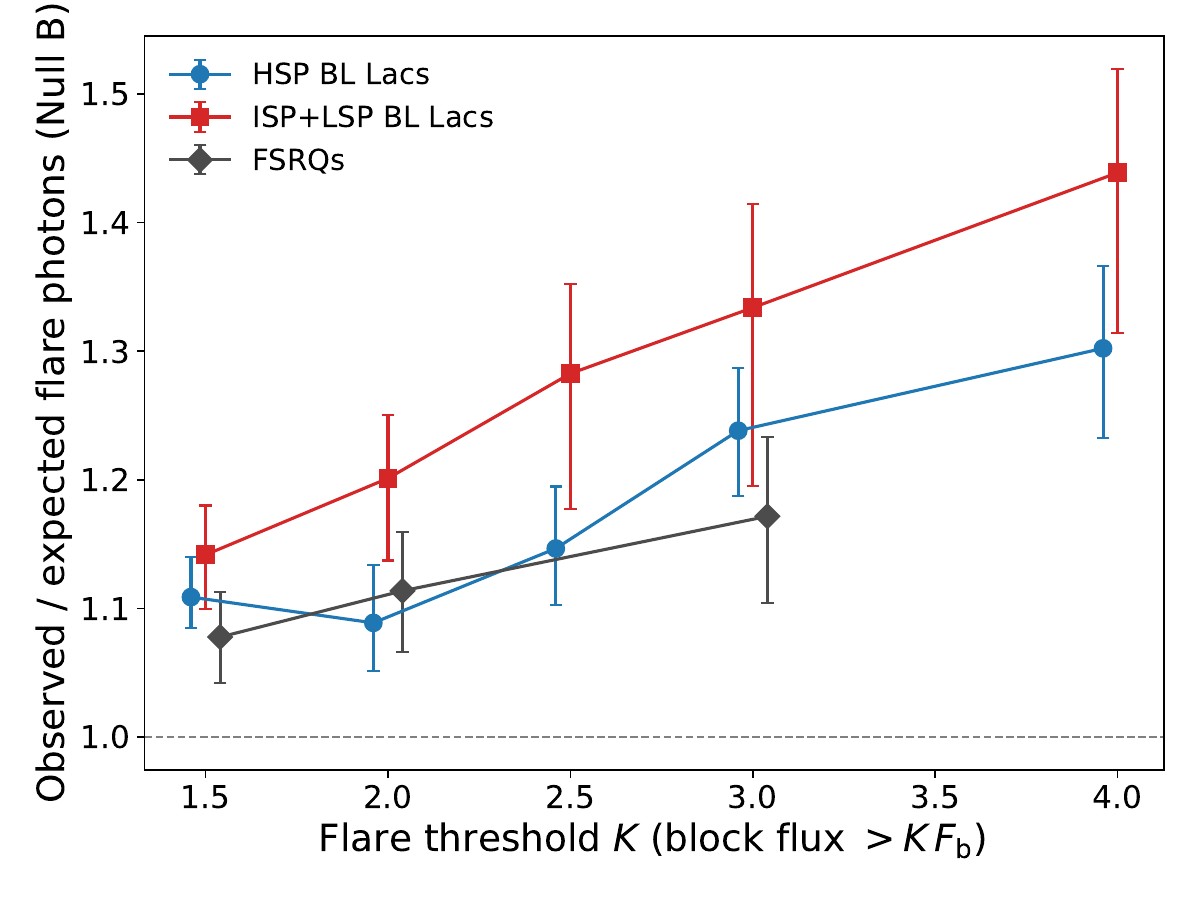}
\caption{Ratio $R$ of observed to expected (Null~B) flare photons ($E\ge20$\,GeV, $P_{\rm src}\ge0.9$) as a function of the flare threshold $K$, for HSP BL Lacs (circles), ISP and LSP BL Lacs (squares) and the FSRQs of \citet{Akbar:2026dct} (diamonds), with the global baseline. A block is a flare if its flux exceeds $K$ times the baseline and lies $3\sigma$ above it. Error bars are 68\% intervals from a source bootstrap. Symbols are shifted slightly in $K$ for clarity.}
\label{fig:ktrend}
\end{figure}

Table~\ref{tab:ktrend} and Figure~\ref{fig:ktrend} give $R$ for different flare thresholds $K$. For the ISP and LSP sources $R$ rises from 1.14 at $K=1.5$ to 1.44 at $K=4$. For the HSPs the values at $K=1.5$ and 2 agree within their errors, and $R$ then rises to 1.30 at $K=4$. The FSRQs of \citet{Akbar:2026dct} also show larger $R$ at higher $K$ (1.08, 1.11 and 1.17 for $K=1.5$, 2 and 3).

This does not by itself show that brighter flares are harder. First, a higher threshold leaves fewer flare photons, and for a constant flare factor $R$ then rises towards $k$ (Section~\ref{sec:kdef}). For the ISP and LSP sources, with $k=1.37$ at $K=2$, this can produce much of the trend. For the HSPs it cannot, because $R=1.30$ at $K=4$ is larger than their $k$ of 1.11. Second, fewer sources contribute at higher $K$ (18 HSPs at $K=4$), and sources with large flares may harden more. Third, the values are not independent, because the flares at $K=4$ are also flares at lower $K$. Only $K=1.5$, 2 and 3 were planned, and the measurement bias was simulated only for $K=2$. We therefore treat the trend as exploratory.

\begin{table}[t]
\centering
\caption{$R$ for different flare thresholds $K$ (global baseline, spike rule), not corrected for the measurement bias. In parentheses: number of sources with flare bins.}
\label{tab:ktrend}
\footnotesize
\setlength{\tabcolsep}{4pt}
\begin{tabular}{lccc}
\toprule
$K$ & HSP & ISP+LSP & FSRQ \\
\midrule
1.5 & 1.109 (44) & 1.142 (38) & 1.078 \\
2 & 1.089 (40) & 1.201 (37) & 1.114 \\
2.5 & 1.147 (31) & 1.283 (33) & \dots \\
3 & 1.238 (28) & 1.334 (29) & 1.172 \\
4 & 1.302 (18) & 1.439 (28) & \dots \\
\bottomrule
\end{tabular}

\par\vspace{3pt}
\begin{minipage}{\columnwidth}\footnotesize\textit{Notes.} FSRQ values from \citet{Akbar:2026dct}. 95\% bootstrap intervals at $K=4$: 1.15$-$1.43 (HSP) and 1.17$-$1.60 (ISP+LSP).\end{minipage}
\end{table}

\subsection{Checks}\label{sec:checks}

Table~\ref{tab:choices} in \ref{app:checks} gives $R$ when one choice at a time is changed: the flare rules, the probability cut, the energy range, the flux estimate and the event class. $R$ stays between 1.076 and 1.106 for the HSPs and between 1.185 and 1.23 for the ISP and LSP sources, within 0.03 of the main values. These values are not corrected for the measurement bias, so they should be compared with 1.02$-$1.03 and not with 1.

Three of the checks answer specific concerns. \textit{Photons counted twice}: photons between 20 and 100\,GeV help to set the GeV flux of their own bin. Photons above 100\,GeV do not, and they give the same ratio (1.090 for the HSPs). Removing each bin's own photons from its flux changes the HSP ratio only to 1.098. \textit{Fixed photon index}: a fixed index overestimates the flare flux if the spectrum hardens. With free-index fluxes, after failed fits are removed, the ratios rise slightly (1.106 and 1.221). \textit{Background}: cosmic-ray background follows the exposure and would hide part of an excess. The cleaner \texttt{SOURCEVETO} events give 1.083 and 1.200.

\subsection{Photon index in flare and quiet bins}\label{sec:index}

If the spectrum hardens in flares, the 0.1$-$100\,GeV photon index should show it. The free-index LCR fits give this index for each bin. We used the bins that pass the cleaning of \ref{app:checks}, which keeps 89\% of the HSP flare bins but only 43\% of their detected quiet bins, because the index of a faint bin is poorly constrained. We then compared two numbers for each source: the measured index change between quiet and flare bins, and the change that the excess of hard photons implies.

For the HSPs the weighted mean change (weights from the inverse variance) is $+0.003\pm0.010$, against $-0.012$ implied by the hard photons. For the ISP and LSP sources it is $-0.054\pm0.013$, against $-0.064$. The two numbers agree in both groups. The ISP and LSP mean, however, is set mostly by BL\,Lac, whose index falls by $0.138\pm0.006$ (0.143 implied). The median change of the group is $+0.03$, and only 15 of its 36 sources are harder in flares, so most ISP and LSP sources show no hardening in this index. Source by source, the two numbers follow each other for the few sources with an index change measured to better than 0.03 (correlation coefficient 0.70 for 18 ISP and LSP sources and 0.98 for six HSPs). The brightest HSPs (Mkn\,421, PKS\,2155$-$304 and PKS\,0447$-$439) show neither an index change nor an excess of hard photons.

We also looked for a change of the spectrum above 20\,GeV. A power law fitted by maximum likelihood to the hard photons in flare and in quiet bins gives an index change of $-0.06\pm0.04$ for the 34 HSPs and $-0.07\pm0.06$ for the 29 ISP and LSP sources with at least five photons in each state. Neither is significant (permutation probabilities 0.06 and 0.16). Among single sources we note BL\,Lac ($-0.36\pm0.16$, probability 0.017), which would not be significant after a correction for the number of sources.

\subsection{Time spent in flares}\label{sec:duty}

\begin{figure}
\centering
\includegraphics[width=\columnwidth]{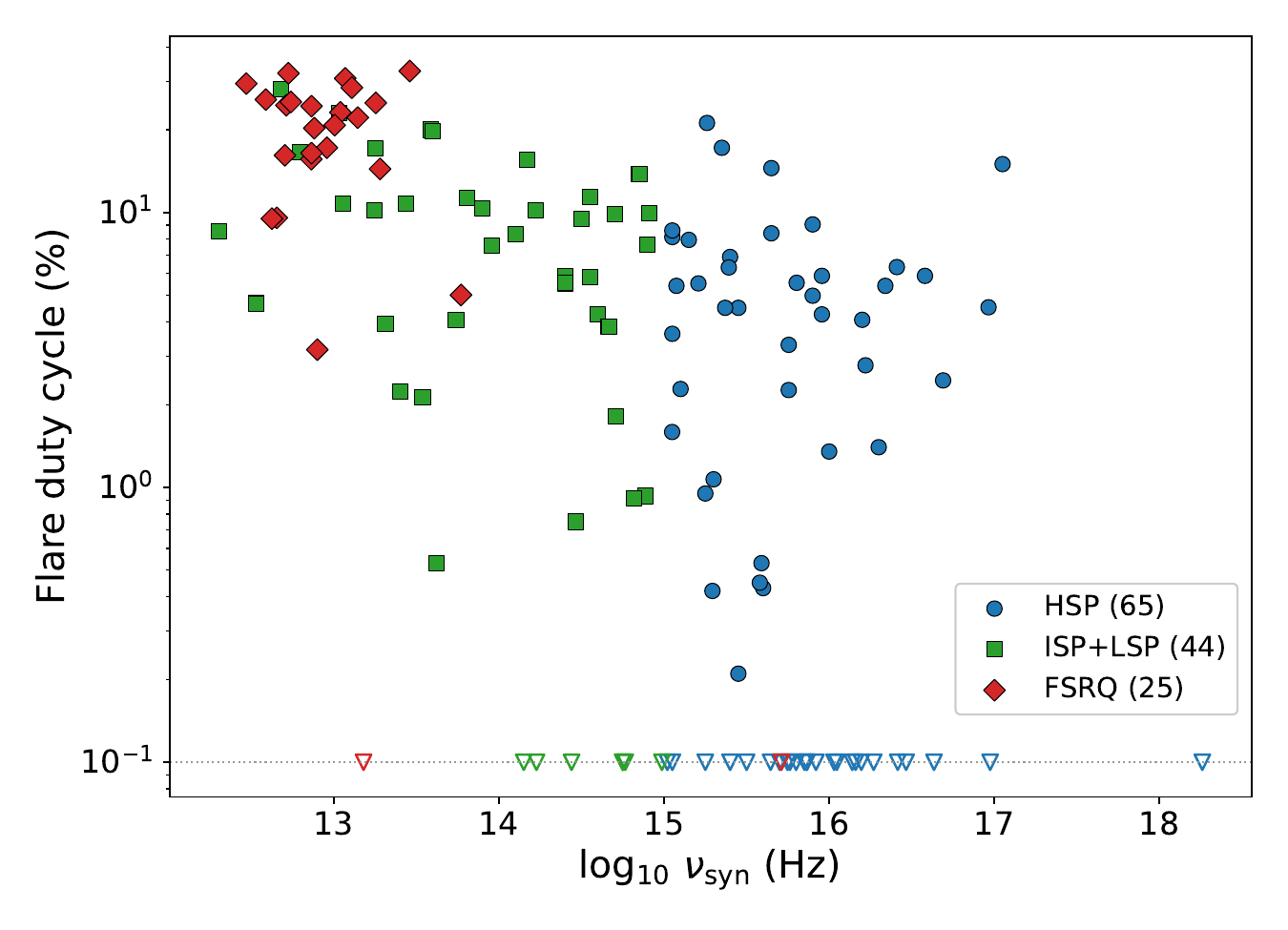}
\caption{Fraction of time in flare bins (global baseline, $K=2$) against synchrotron peak frequency for 65 HSP (circles) and 44 ISP and LSP (squares) BL Lacs of this paper and 25 of the 27 FSRQs of \citet{Akbar:2026dct} with a synchrotron peak frequency in 4LAC-DR3 (diamonds). Open triangles on the dotted line at 0.1\% mark sources without flare bins.}
\label{fig:duty}
\end{figure}

The fraction of time a source spends in flare bins, its duty cycle, falls with synchrotron peak frequency (Figure~\ref{fig:duty}). The median is 1.4\% for HSPs, 6.7\% for ISP and LSP sources and 22\% for the 27 FSRQs of \citet{Akbar:2026dct}, and the Spearman correlation between duty cycle and $\log\nusyn$ is $\rho=-0.61$ over the 134 sources with a synchrotron peak frequency and $-0.43$ for the 109 BL Lacs among them. Part of this trend could come from the light curves: HSPs are fainter at GeV energies and more often have monthly light curves, in which short flares are harder to find. We tested this by injecting flares of three times the baseline flux into the observed light curves and recovering them with the same rules. Flares of 28 days are recovered with probability $P_{\rm rec}\ge0.8$ in 76 of the 78 weekly light curves (56 of 58 BL Lacs and all 20 weekly FSRQs) but in none of the 60 monthly ones. Restricted to weekly light curves, where flares are found reliably, the correlation is $\rho=-0.71$ ($-0.57$ for the 58 weekly BL Lacs). Among the monthly BL Lacs alone it is not significant ($\rho=-0.22$, $p=0.12$). The cadence of the light curves therefore does not appear to explain the trend: HSPs spend less time above twice their median flux than other blazars. Further checks are given in \ref{app:duty}.

\subsection{Search for excesses outside flares}\label{sec:scan}

The flare test cannot see an excess of hard photons that lies outside flares. After the main results were known, we therefore ran the window search of \citet{Akbar:2026dct} on all 111 sources. It compares the number of hard photons in windows of 1~week to 8~years with the Null~B expectation, and finds the window with the strongest excess in each source (\ref{app:scan}). We quote the false-discovery rate $q$ \citep{Benjamini1995}, which accounts for the 111 sources searched, and call a window significant if $q<0.01$.

\begin{figure*}
\centering
\includegraphics[width=0.9\textwidth]{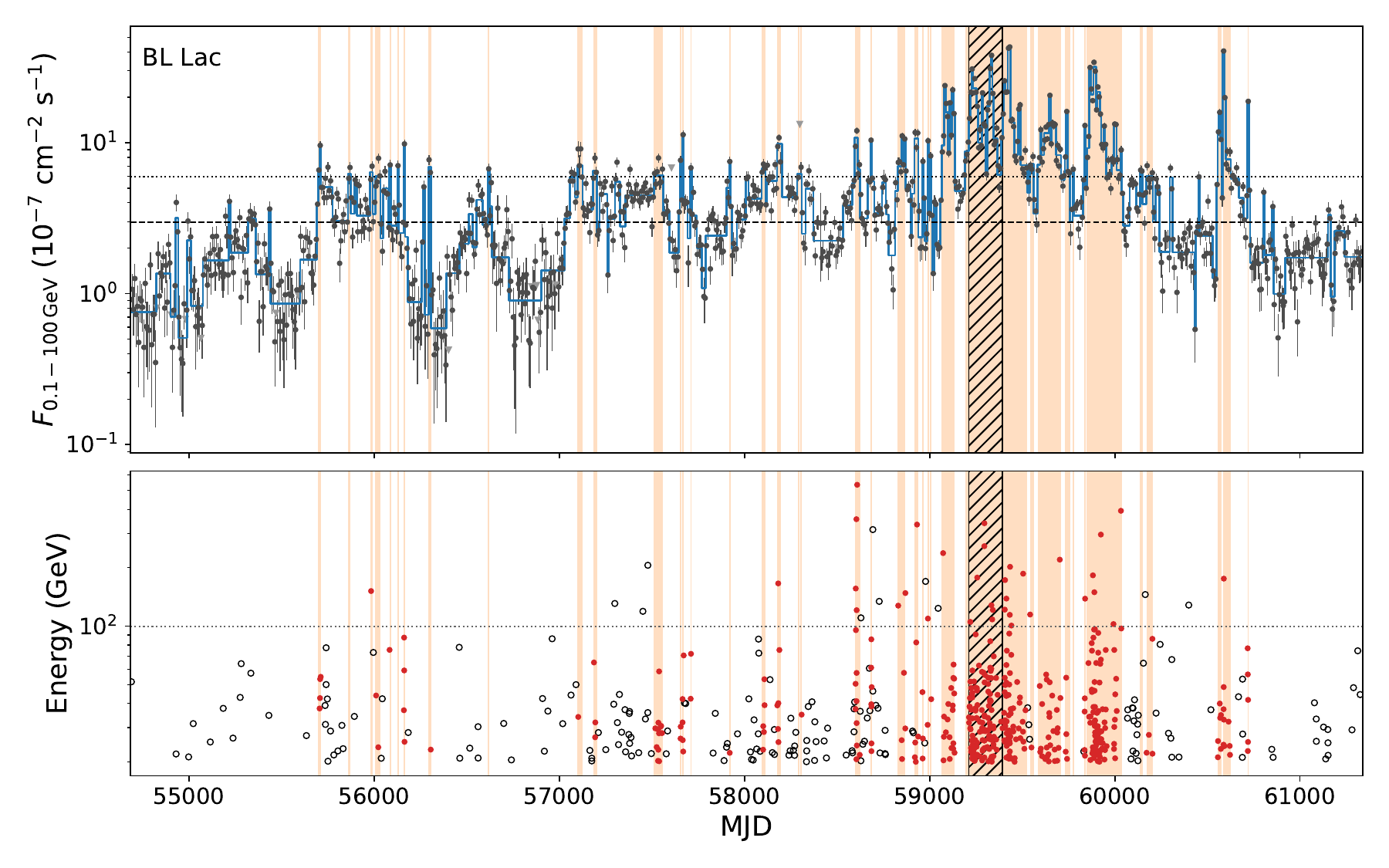}
\caption{BL\,Lac. Top: weekly 0.1$-$100\,GeV photon flux from the LCR (points; triangles are upper limits), Bayesian blocks (solid), baseline $F_{\rm b}$ (dashed) and the flare threshold $2F_{\rm b}$ (dotted). Shaded intervals are flare bins (global baseline, $K=2$). Bottom: energies and arrival times of photons with $E\ge20$\,GeV and $P_{\rm src}\ge0.9$; filled red circles fall in flare bins and open black circles in quiet bins. The dotted line marks 100\,GeV. The hatched interval (MJD 59212$-$59394) is the window found by the search of Section~\ref{sec:scan}, with 127 photons against 71.6 expected under Null~B.}
\label{fig:lcbll}
\end{figure*}

Two sources have a significant window: BL\,Lac ($q=7\times10^{-4}$; 127 photons against 71.6 between MJD 59212 and 59394; Figure~\ref{fig:lcbll}) and PKS\,0537$-$441 ($q=0.002$; 25 against 6.5 between MJD 55271 and 55327). Both windows lie inside GeV flares, with a mean flux 5.5 times the baseline. They show flares with more hard photons than their GeV flux predicts, not emission in quiescence. No source has a significant window outside flares. The strongest candidates are Mkn\,501 over eight years with its GeV flux near the baseline (427 against 333.6, $q=0.033$) and PMN\,J1603$-$4904 close to the Galactic plane (27 against 9.4, $q=0.058$).

\section{Discussion}\label{sec:discussion}

\subsection{Quiescent VHE photons from HSPs}

HSPs spend about 1\% of their time in flares, so most of their hard photons arrive in quiescence even if the hard emission follows the GeV flux exactly. In AP21, 92\% of the VHE photons are expected in quiescence and 91\% are observed there. The quiescent VHE emission found by \citet{2026ApJS..282...35A} is real, but its amount is what the GeV light curves predict. It does not require a component separate from the one that makes the GeV flares.

The test does not exclude such a component either. If a fraction $f$ of the hard photons came from emission that is constant in time, $R$ would fall to about $1-0.6f$ for the HSPs, because Null~A predicts 0.40 times as many flare photons as Null~B. The lower end of the corrected interval, 0.99, then allows only a few per cent of constant emission, provided that the variable part does not harden in flares. If it does harden, the excess in flares can hide a larger constant part. The timing test alone cannot separate the two.

Among the HSPs we find no source like PKS\,1510$-$089, whose hard emission stayed high while its GeV flux fell \citep{Hess2023PKS1510,Akbar:2026dct}. The window search finds no significant excess outside flares, with Mkn\,501 as the strongest candidate (Section~\ref{sec:scan}).

\subsection{Flare hardening without bright external photon fields}\label{sec:hard}

The flare factors of Section~\ref{sec:kcomp} correspond to small changes of the spectral shape. The GeV photon flux is dominated by photons near 0.1\,GeV. If the photon index falls by $\Delta\Gamma$, the ratio of the photon flux above 20\,GeV to that above 0.1\,GeV rises by $200^{\Delta\Gamma}$. The corrected factors give $\Delta\Gamma\approx0.01$ for the HSPs, which is consistent with no change, and 0.05 for the ISP and LSP sources, against 0.05$-$0.06 for the FSRQs.

The broad-line regions of the ISP and LSP sources are much fainter than those of FSRQs, although not absent (BL\,Lac, PKS\,0426$-$380 and PKS\,0537$-$441 show broad lines). If the spike rule is accepted, these sources harden in flares by about as much as FSRQs. This suggests that the hardening does not need bright external photon fields. The evidence is limited: it depends on the spike rule, BL\,Lac carries much of it, and most ISP and LSP sources show no change of the GeV index (Section~\ref{sec:index}). A change of the electron distribution during flares, such as a higher maximum energy, can harden the spectrum in both synchrotron self-Compton and external Compton models. Harder-when-brighter trends are known from LAT light curves of single sources \citep{2024ApJ...977..111A,2025MNRAS.539.2185M}, although for BL Lacs as a class the photon index becomes softer when brighter \citep{2025PhRvD.111l3052S}. The two need not conflict. Our test gives most weight to the brightest flares and the hardest photons, while correlations between index and flux average over all bins.

FSRQs and BL Lacs differ in how the GeV index and the hard photons compare. In FSRQs the index hardens by about 0.16 in flares, two to three times the change implied by their hard photons \citep{Akbar:2026dct}. Part of their GeV hardening does not reach energies above 20\,GeV. In BL Lacs the two agree (Section~\ref{sec:index}), but this comparison rests mainly on BL\,Lac itself. The external photon field of FSRQs could cause the difference, through a spectral break, Klein$-$Nishina effects or absorption in the broad-line region, but these data cannot show it.

The HSPs harden less than the ISP and LSP sources, if at all. One possible reason is that HSPs are observed above 20\,GeV near or below the peak of their inverse Compton component, where the spectrum is flat and a shift of the peak changes the number of photons less than it does above the peak. We have not tested this with a spectral model. The result with the local baseline and the rise of $R$ with $K$ may indicate that the strongest HSP flares are harder, but the rise with $K$ is exploratory (Section~\ref{sec:ktrend}). The two best-studied HSPs behave differently. Mkn\,421 \citep{mrk421} follows Null~B, and Mkn\,501 \citep{mrk501} has twice the expected number of flare photons, but in only two flare bins.

\subsection{Limitations}\label{sec:limits}

The sample includes only sources with LCR light curves, that is, variable sources, so the results do not describe steady BL Lacs. The spike rule was added after the first comparison, and without it the ISP and LSP excess is not significant when all sources are kept. Monthly light curves miss short flares, so photons from these flares are counted as quiet. The bias correction leaves out between one and five sources per group that the simulation cannot reproduce, and in the simulated light curves most HSPs have no variability within Bayesian blocks, which may underestimate flares created by noise in faint sources. The simulation underestimates the fraction of faint detections ($\mathrm{TS}<25$) in faint sources, so its errors are too small there. The bias of $R$ was simulated only for $K=2$ and the main photon selection, and the bias of $k$ was estimated from that of $R$.

\section{Summary}\label{sec:summary}

We tested whether photons above 20\,GeV from 111 BL Lac objects follow their GeV flares, using flare rules and an order of tests fixed in advance.
\begin{itemize}
\item In the 21 sources whose light curves were studied by \citet{2026ApJS..282...35A} (20 HSPs and one ISP), 91\% of the VHE photons arrive in quiescence. If the hard-photon rate follows the GeV flux, 92\% are expected there. A separate quiescent component is not required, although it is not excluded.
\item HSP flares contain 1140 hard photons against 1047 expected. After correction for the measurement bias the ratio is 1.06 (0.99$-$1.14), which is not a significant excess. For flares defined relative to the surrounding year it is 1.21 (1.07$-$1.37). The brightest HSPs show no excess.
\item For ISP and LSP sources the corrected ratio is 1.18 (1.03$-$1.27) after failed light-curve bins are removed, a rule added after the first comparison. Without the rule it is 1.09 (0.82$-$1.25). BL\,Lac itself carries much of the excess.
\item The flare factor $k$, the number of hard photons per unit GeV flux in flares relative to quiet bins, allows a comparison between classes. After an approximate bias correction it is 1.07 (0.99$-$1.19) for HSPs, 1.32 (1.08$-$1.55) for ISP and LSP sources, and 1.32 (0.93$-$1.81) for FSRQs, calculated in the same way from the counts of \citet{Akbar:2026dct}. If the ISP and LSP result holds, it suggests that flare hardening does not need the bright external photon fields of FSRQs.
\item The measured change of the GeV photon index in flares agrees with the change implied by the hard photons, mainly because of BL\,Lac and a few bright sources. Changes to the flare rules, photon selection, flux estimate and event class change $R$ by at most 0.03. $R$ rises with the flare threshold, but part of this rise is expected for a constant flare factor.
\item A search of all sources for time windows with more hard photons than the GeV flux predicts finds significant cases ($q<0.01$) only inside flares (BL\,Lac and PKS\,0537$-$441). No BL Lac shows a significant steady hard component like that of PKS\,1510$-$089; Mkn\,501 is the strongest candidate ($q=0.033$).
\item The median fraction of time in flares falls with synchrotron peak frequency, from 22\% for FSRQs to 6.7\% for ISP and LSP sources and 1.4\% for HSPs. The cadence of the light curves does not appear to explain this.
\end{itemize}

\section*{Data availability}
The LAT photon data are public at the Space Science Data Center of the Italian Space Agency, and the light curves are public in the Fermi-LAT Light Curve Repository.

\section*{Acknowledgements}
This work used data from the Fermi Large Area Telescope, retrieved from the Space Science Data Center of the Italian Space Agency, and the Fermi-LAT Light Curve Repository. Software: Fermitools \citep{Fermitools2019}, astropy \citep{Astropy2022}, numpy \citep{harris2020array} and matplotlib \citep{Hunter:2007}.

\appendix

\section{Sample}\label{app:sample}
\setcounter{table}{0}

Table~\ref{tab:sample} lists the 111 sources with their photon counts.

\begin{table*}[p]
\centering
\caption{The 111 4FHL BL Lac objects analysed, grouped by SED class.}
\label{tab:sample}
\scriptsize
\renewcommand{\arraystretch}{0.98}
\begin{tabular}{llcccrr}
\toprule
Source & 4FGL & $\log\nu_{\rm syn}$ & Cadence & $N_{20}$ & $N_{\rm obs}$ & $N_{\rm exp}$ \\
\midrule
\multicolumn{7}{c}{HSP BL Lacs (65)} \\
\midrule
NVSS\,J000922+503028 & J0009.3+5030 & 15.1 & M & 55 & 4 & 3.4 \\
KUV\,00311$-$1938 & J0033.5$-$1921 & 15.9 & W & 98 & 0 & 0.0 \\
1ES\,0033+595 & J0035.9+5950 & 17.1 & M & 192 & 63 & 55.7 \\
GB6\,J0045+2127 & J0045.3+2128 & 15.9 & M & 67 & 16 & 13.3 \\
1RXS\,J005117.7$-$624154 & J0051.2$-$6242 & 16.0 & M & 112 & 13 & 15.7 \\
RX\,J0131.0+6120 & J0131.1+6120 & 17.0 & M & 74 & 8 & 7.4 \\
B3\,0133+388 & J0136.5+3906 & 16.0 & W & 303 & 0 & 0.0 \\
SUMSS\,J014347$-$584550 & J0143.7$-$5846 & 16.6 & M & 59 & 6 & 6.4 \\
1RXS\,J015658.6$-$530208 & J0156.9$-$5301 & 18.3 & M & 28 & 0 & 0.0 \\
RX\,J0159.5+1047 & J0159.5+1046 & 15.8 & M & 29 & 0 & 0.0 \\
3HSP\,J020921.1$-$522922 & J0209.3$-$5228 & 16.1 & W & 138 & 0 & 0.0 \\
PKS\,0301$-$243 & J0303.4$-$2407 & 15.4 & W & 135 & 31 & 25.6 \\
RX\,J0338.4+1302 & J0338.5+1302 & 15.9 & M & 64 & 0 & 0.0 \\
PKS\,0447$-$439 & J0449.4$-$4350 & 15.7 & W & 588 & 117 & 123.0 \\
1ES\,0502+675 & J0507.9+6737 & 17.0 & M & 235 & 0 & 0.0 \\
TXS\,0518+211 & J0521.7+2112 & 15.2 & W & 333 & 70 & 68.9 \\
1RXS\,J054357.3$-$553206 & J0543.9$-$5531 & 16.7 & W & 188 & 11 & 14.5 \\
PMN\,J0622$-$2605 & J0622.3$-$2605 & 15.4 & M & 77 & 12 & 10.2 \\
TXS\,0628$-$240 & J0630.9$-$2406 & 15.2 & W & 181 & 0 & 0.0 \\
1ES\,0647+250 & J0650.7+2503 & 16.3 & W & 289 & 18 & 11.9 \\
PMN\,J0746$-$4755 & J0746.6$-$4754 & 15.3 & M & 75 & 56 & 40.1 \\
1ES\,0806+524 & J0809.8+5218 & 15.8 & W & 185 & 26 & 20.8 \\
Ton\,0396 & J0915.9+2933 & 15.6 & M & 59 & 0 & 0.0 \\
PMN\,J0953$-$0840 & J0953.0$-$0840 & 15.2 & M & 69 & 1 & 2.3 \\
1H\,1013+498 & J1015.0+4926 & 15.6 & W & 371 & 9 & 5.2 \\
RX\,J1023.9$-$4336 & J1023.8$-$4335 & 16.0 & M & 47 & 0 & 0.0 \\
Mkn\,421 & J1104.4+3812 & 16.2 & W & 2255 & 160 & 163.8 \\
RBS\,0958 & J1117.0+2013 & 16.2 & M & 65 & 12 & 7.9 \\
RBS\,1040 & J1150.6+4154 & 15.5 & W & 77 & 0 & 0.0 \\
B2\,1215+30 & J1217.9+3007 & 15.2 & W & 229 & 32 & 29.4 \\
PG\,1218+304 & J1221.3+3010 & 16.3 & W & 268 & 0 & 0.0 \\
1RXS\,J130421.2$-$435308 & J1304.3$-$4353 & 15.5 & M & 85 & 5 & 8.8 \\
1RXS\,J130737.8$-$425940 & J1307.6$-$4259 & 15.9 & M & 68 & 0 & 0.0 \\
NVSS\,J141826$-$023336 & J1418.4$-$0233 & 15.7 & W & 100 & 0 & 0.0 \\
PKS\,1424+240 & J1427.0+2348 & 15.3 & W & 411 & 2 & 4.3 \\
PKS\,1440$-$389 & J1443.9$-$3908 & 15.7 & W & 232 & 63 & 69.7 \\
RBS\,1432 & J1448.0+3608 & 15.4 & M & 68 & 5 & 6.1 \\
1H\,1515+660 & J1517.7+6525 & 16.6 & M & 64 & 0 & 0.0 \\
TXS\,1515$-$273 & J1518.0$-$2731 & 15.1 & M & 34 & 3 & 4.5 \\
PG\,1553+113 & J1555.7+1111 & 15.6 & W & 1028 & 9 & 9.9 \\
PMN\,J1610$-$6649 & J1610.7$-$6648 & 15.7 & M & 156 & 0 & 0.0 \\
Mkn\,501 & J1653.8+3945 & 15.5 & W & 700 & 18 & 8.2 \\
1H\,1720+117 & J1725.0+1152 & 15.4 & W & 130 & 0 & 0.0 \\
I\,Zw 187 & J1728.3+5013 & 16.3 & M & 137 & 23 & 19.1 \\
B2\,1811+31 & J1813.5+3144 & 15.1 & M & 75 & 27 & 16.7 \\
NVSS\,J182338$-$345412 & J1823.6$-$3453 & 16.4 & M & 93 & 12 & 10.1 \\
GB6\,J1838+4802 & J1838.8+4802 & 15.8 & W & 149 & 0 & 0.0 \\
NVSS\,J184425+154646 & J1844.4+1547 & 15.1 & M & 49 & 11 & 12.0 \\
1H\,1914$-$194 & J1917.7$-$1921 & 15.1 & M & 99 & 0 & 0.0 \\
87GB\,192614.4+614823 & J1926.8+6154 & 16.0 & M & 80 & 7 & 4.2 \\
RX\,J1931.1+0937 & J1931.1+0937 & 15.9 & M & 110 & 20 & 17.5 \\
87GB\,194024.3+102612 & J1942.7+1033 & 15.1 & M & 97 & 22 & 17.7 \\
1ES\,1959+650 & J2000.0+6508 & 16.0 & W & 829 & 128 & 101.3 \\
MG4\,J200112+4352 & J2001.2+4353 & 15.3 & M & 71 & 43 & 34.4 \\
PKS\,2005$-$489 & J2009.4$-$4849 & 15.3 & W & 142 & 5 & 2.6 \\
3HSP\,J205350.7+292314 & J2053.8+2922 & 16.2 & M & 53 & 0 & 0.0 \\
RGB\,J2056+496 & J2056.7+4939 & 15.0 & M & 109 & 0 & 0.0 \\
3HSP\,J212743.0+361305 & J2127.7+3612 & 15.6 & M & 19 & 0 & 0.8 \\
RBS\,1752 & J2131.5$-$0916 & 16.5 & M & 14 & 0 & 0.0 \\
PKS\,2155$-$304 & J2158.8$-$3013 & 15.8 & W & 766 & 58 & 63.6 \\
RGB\,J2243+203 & J2243.9+2021 & 15.0 & W & 133 & 10 & 7.2 \\
1RXS\,J230437.1+370506 & J2304.6+3704 & 16.4 & M & 25 & 0 & 0.0 \\
1ES\,2321+419 & J2323.8+4210 & 15.9 & M & 64 & 0 & 0.0 \\
1ES\,2322$-$409 & J2324.7$-$4041 & 15.8 & M & 44 & 4 & 2.8 \\
1ES\,2344+514 & J2347.0+5141 & 16.2 & W & 162 & 0 & 0.0 \\
\bottomrule
\end{tabular}
\end{table*}

\begin{table*}[p]
\ContinuedFloat
\centering
\caption{(continued)}
\scriptsize
\renewcommand{\arraystretch}{0.98}
\begin{tabular}{llcccrr}
\toprule
Source & 4FGL & $\log\nu_{\rm syn}$ & Cadence & $N_{20}$ & $N_{\rm obs}$ & $N_{\rm exp}$ \\
\midrule
\multicolumn{7}{c}{ISP and LSP BL Lacs (44)} \\
\midrule
1RXS\,J002159.2$-$514028 & J0021.9$-$5140 & 14.8 & M & 30 & 1 & 1.3 \\
RX\,J0035.2+1515 & J0035.2+1514 & 15.0 & M & 34 & 0 & 0.0 \\
S2\,0109+22 & J0112.1+2245 & 13.8 & W & 109 & 30 & 27.5 \\
PKS\,0118$-$272 & J0120.4$-$2701 & 14.2 & W & 100 & 0 & 0.0 \\
MG1\,J021114+1051 & J0211.2+1051 & 14.2 & W & 96 & 45 & 25.5 \\
3C\,66A & J0222.6+4302 & 14.8 & W & 363 & 109 & 100.5 \\
PKS\,0235+164 & J0238.6+1637 & 13.0 & W & 50 & 38 & 31.9 \\
4C\,+47.08 & J0303.6+4716 & 13.3 & W & 40 & 4 & 2.7 \\
PMN\,J0334$-$3725 & J0334.2$-$3725 & 13.4 & W & 53 & 4 & 4.0 \\
PKS\,0426$-$380 & J0428.6$-$3756 & 12.7 & W & 155 & 84 & 90.0 \\
MG2\,J043337+2905 & J0433.6+2905 & 12.3 & M & 45 & 14 & 15.8 \\
TXS\,0506+056 & J0509.4+0542 & 14.5 & W & 92 & 18 & 17.1 \\
GB6\,J0515+1527 & J0515.8+1527 & 14.2 & M & 30 & 0 & 0.0 \\
PKS\,0537$-$441 & J0538.8$-$4405 & 12.8 & W & 193 & 87 & 75.8 \\
TXS\,0603+476 & J0607.4+4739 & 13.7 & M & 52 & 3 & 5.9 \\
S5\,0716+71 & J0721.9+7120 & 14.2 & W & 454 & 204 & 156.9 \\
PKS\,0735+17 & J0738.1+1742 & 13.4 & W & 125 & 30 & 39.3 \\
PMN\,J0810$-$7530 & J0811.0$-$7529 & 14.7 & W & 96 & 0 & 0.0 \\
OJ\,014 & J0811.4+0146 & 12.5 & W & 28 & 5 & 2.9 \\
GB6\,J0814+6431 & J0814.6+6430 & 13.9 & M & 20 & 11 & 5.6 \\
PKS\,0823$-$223 & J0825.9$-$2230 & 13.5 & W & 101 & 7 & 5.3 \\
OJ\,287 & J0854.8+2006 & 13.2 & W & 46 & 12 & 12.0 \\
GB6\,J1037+5711 & J1037.7+5711 & 14.5 & W & 140 & 1 & 3.2 \\
TXS\,1055+567 & J1058.6+5627 & 14.7 & W & 109 & 0 & 0.0 \\
ON\,246 & J1230.2+2517 & 14.7 & W & 58 & 30 & 19.1 \\
B2\,1229+29 & J1231.7+2847 & 14.9 & M & 39 & 10 & 9.8 \\
PG\,1246+586 & J1248.3+5820 & 14.9 & W & 192 & 1 & 4.2 \\
NVSS\,J131921+775823 & J1319.8+7759 & 14.4 & M & 16 & 0 & 0.0 \\
TXS\,1452+516 & J1454.4+5124 & 14.7 & W & 83 & 11 & 8.1 \\
AP\,Librae & J1517.7$-$2422 & 14.0 & W & 109 & 23 & 18.3 \\
GB6\,J1542+6129 & J1543.0+6130 & 14.5 & W & 124 & 38 & 28.8 \\
PMN\,J1603$-$4904 & J1603.8$-$4903 & 14.4 & W & 240 & 52 & 27.8 \\
NVSS\,J170433$-$052839 & J1704.5$-$0527 & 14.8 & M & 25 & 0 & 0.0 \\
S4\,1749+70 & J1748.6+7005 & 14.1 & W & 172 & 40 & 42.0 \\
RX\,J1754.1+3212 & J1754.2+3212 & 14.5 & M & 60 & 21 & 16.9 \\
S5\,1803+784 & J1800.6+7828 & 13.3 & W & 108 & 41 & 54.1 \\
TXS\,1902+556 & J1903.2+5540 & 13.6 & W & 176 & 4 & 1.8 \\
PMN\,J1921$-$1607 & J1921.8$-$1607 & 14.7 & M & 39 & 1 & 2.2 \\
7C\,2010+4619 & J2012.0+4629 & 14.6 & W & 114 & 17 & 14.8 \\
B2\,2114+33 & J2116.2+3339 & 14.9 & M & 71 & 12 & 12.1 \\
MH\,2136$-$428 & J2139.4$-$4235 & 14.4 & W & 95 & 18 & 12.3 \\
BL\,Lac & J2202.7+4216 & 13.6 & W & 631 & 448 & 337.0 \\
PMN\,J2234$-$2656 & J2234.1$-$2656 & 13.6 & M & 14 & 7 & 5.8 \\
PKS\,2233$-$148 & J2236.5$-$1433 & 13.1 & W & 38 & 20 & 11.7 \\
\midrule
\multicolumn{7}{c}{No SED class (2)} \\
\midrule
1RXS\,J194455.3$-$214318 & J1944.9$-$2143 & \dots & M & 35 & 0 & 0.0 \\
NVSS\,J214637$-$134359 & J2146.5$-$1344 & \dots & M & 51 & 0 & 0.0 \\
\bottomrule
\end{tabular}

\par\vspace{3pt}
\begin{minipage}{0.9\textwidth}\footnotesize\textit{Notes.} $\log\nu_{\rm syn}$: synchrotron peak frequency in Hz from 4LAC-DR3. Cadence: light-curve binning used for the flare states, W weekly and M monthly (Section~\ref{sec:lcr}). $N_{20}$: photons with $E\ge20$\,GeV and $P_{\rm src}\ge0.9$ in good time bins (\texttt{SOURCE} class). $N_{\rm obs}$: photons in flare bins (global baseline, $K=2$, spike rule). $N_{\rm exp}$: number expected in flare bins under Null~B.\end{minipage}
\end{table*}

\section{Checks of the main result}\label{app:checks}
\setcounter{table}{0}

Table~\ref{tab:choices} lists $R$ when one choice at a time is changed from the main test. Which checks were planned is given in Sections~\ref{sec:prereg} and \ref{sec:changes}.

\textit{Flare rules and photon selection.} The smallest HSP ratio is found for $p_0=0.01$ ($z_\phi=+2.0$). The $2\sigma$ variant gives exactly the main result, because every block above twice the baseline already lies more than $3\sigma$ above it: the flux threshold $K$, not the significance requirement, sets the flare states. A stricter probability cut raises the ratio (HSP 1.082, 1.089 and 1.097 for $P_{\rm src}\ge0.8$, 0.9 and 0.95), as expected if background events, whose rate follows the exposure, hide part of an excess.

\textit{Photons that enter the light-curve fits.} The LCR fluxes are fitted to photons between 0.1 and 100\,GeV, so the hard photons between 20 and 100\,GeV also help to set the flux of their own bin. In faint, hard sources a few of them could lift a bin into a flare, and Null~B would then count them as flare photons. Photons above 100\,GeV cannot do this. The two energy ranges give the same ratio: 1.089 and 1.090 for HSPs, 1.20 and 1.23 for ISP and LSP sources. As a direct check, we removed from each bin's flux the share of its own photons between 20 and 100\,GeV (the sum of their probabilities divided by the bin exposure averaged over the source spectrum) and rebuilt the flare states with the same rules. The median flux change in bins with hard photons is 2.3\%. The HSP ratio becomes 1.098 (1.070 if the exposure correction is halved), and 1.23 for the monthly sources.

\textit{Free-index fluxes.} The LCR fluxes assume a fixed photon index. If spectra harden in flares, a fixed-index fit overestimates the flare flux and Null~B expects too many flare photons. The free-index LCR curves contain failed fits: we found 36 single-week fluxes in 19 BL Lacs up to $10^9$ times the source median, several on the same weeks in unrelated sources and on weeks that also fail in FSRQs. We therefore used a free-index flux only where the bin is a fixed-index detection, the free fit has $\mathrm{TS}\ge25$ and a photon index between 1 and 4, the free flux is at most ten times the fixed-index flux, and the bin is not an isolated spike. These conditions hold in 46\% of the detected bins, mostly in the bright sources; the other bins keep the fixed-index flux. The ratios become 1.106 (HSP; bootstrap 1.02$-$1.23) and 1.221 (ISP and LSP; 1.07$-$1.32). The excess is therefore not produced by the fixed index. The same conditions select the bins used for the photon index in Section~\ref{sec:index}.

\textit{Event class.} We repeated the full analysis with \texttt{SOURCEVETO} events, the matching response and isotropic template; all 111 fits converge. The selection keeps 12808 HSP and 4786 ISP and LSP photons, about 4\% fewer than \texttt{SOURCE}. The HSP ratio is 1.083 (1090 against 1006.7; 26 sources with an excess against 14, $p=0.040$; bootstrap 1.02$-$1.18; $z_\phi=+2.2$), and the ISP and LSP ratio is 1.200 (1448 against 1206.8; 25 against 12; bootstrap 1.07$-$1.29; $z_\phi=+7.1$).

\textit{Stability of single sources.} The 2\% flux change of the previous check moves about a fifth of the flare bins of the HSPs into or out of a flare, mostly in faint monthly sources whose blocks lie close to twice the baseline. $R$ for the group barely moves. Flare states of single faint sources should therefore not be read individually.

\begin{table}[t]
\centering
\caption{$R$ under Null~B when one choice at a time is changed from the main test (global baseline, spike rule).}
\label{tab:choices}
\footnotesize
\setlength{\tabcolsep}{4pt}
\begin{tabular}{lcc}
\toprule
Change & HSP & ISP+LSP \\
\midrule
None (main test) & 1.089 & 1.201 \\
$p_0=0.01$ / $0.1$ & 1.076 / 1.080 & 1.212 / 1.196 \\
Flare block $>2\sigma$ / $>5\sigma$ & 1.089 / 1.090 & 1.201 / 1.198 \\
$P_{\rm src}\ge0.8$ / $P_{\rm src}\ge0.95$ & 1.082 / 1.097 & 1.185 / 1.206 \\
20$-$100\,GeV / $>100$\,GeV only & 1.089 / 1.090 & 1.20 / 1.23 \\
Own-bin photons removed from flux & 1.098 & \dots \\
Free-index fluxes (cleaned) & 1.106 & 1.221 \\
\texttt{SOURCEVETO} events & 1.083 & 1.200 \\
\bottomrule
\end{tabular}

\par\vspace{3pt}
\begin{minipage}{\columnwidth}\footnotesize\textit{Notes.} Main test: $E\ge20$\,GeV, $P_{\rm src}\ge0.9$, $p_0=0.05$, $K=2$, $3\sigma$, fixed-index LCR fluxes, \texttt{SOURCE} events. Ratios are not corrected for the measurement bias, $R_{\rm sim}=1.029$ (HSP) and 1.019 (ISP and LSP) for the main test (Table~\ref{tab:bias}).\end{minipage}
\end{table}

\section{Duty cycle}\label{app:duty}
\setcounter{table}{0}

Flares of 90 days are recovered with probability $P_{\rm rec}\ge0.8$ in 54 of the 65 HSPs, and restricted to BL Lacs with $P_{\rm rec}\ge0.8$ for 90-day flares the correlation between duty cycle and $\log\nusyn$ is $\rho=-0.49$. With the local baseline it is $\rho=-0.44$ for weekly BL Lacs. The duty cycle also follows the 4FGL-DR4 variability index ($\rho=+0.72$ for BL Lacs), which is lower for HSPs ($\rho=-0.40$ against $\log\nusyn$); since that index itself measures how much a source varies, this does not separate the two.

\section{Window search}\label{app:scan}
\setcounter{table}{0}

Windows of 1~week to 8~years were slid over each light curve, and in each window the number of photons above 20\,GeV was compared with the Null~B expectation through the Poisson likelihood ratio. The largest ratio of each source was compared with its distribution in 20000 simulations in which the photons were redrawn under Null~B and the GeV fluxes within their errors, and the probabilities were converted to false-discovery rates over the 111 sources \citep{Benjamini1995}. None of the 20000 simulations reached the observed value in BL\,Lac and PKS\,0537$-$441, so for these two sources we ran 500000 more with new random numbers. Of these, 2 and 18 reach it, which gives $p=6.0\times10^{-6}$ and $3.8\times10^{-5}$, and we use these probabilities for their $q$. Three light-curve bins with an upper limit of $-1$, a placeholder for a failed fit, were treated as bad. PKS\,0537$-$441 was also found by the scan of the FSRQ sample of \citet{Akbar:2026dct}, where it is a comparison source.

\bibliographystyle{elsarticle-harv}
\bibliography{bllac_timing}

\end{document}